\documentclass[conference]{IEEEtran}
\IEEEoverridecommandlockouts
\usepackage{cite}
\usepackage{amsmath,amssymb,amsfonts}
\usepackage{algorithmic}
\usepackage{graphicx}
\usepackage{textcomp}
\usepackage{xcolor}
\usepackage[hyphens]{url}
\usepackage{tikz}
\usetikzlibrary{shapes.geometric, arrows.meta, positioning, fit, backgrounds, calc}
\def\BibTeX{{\rm B\kern-.05em{\sc i\kern-.025em b}\kern-.08em
    T\kern-.1667em\lower.7ex\hbox{E}\kern-.125emX}}
\begin{document}

\title{Pairing Quantum Algorithms with Hardware Platforms for Nonlinear Rotating Machinery}

\author{\IEEEauthorblockN{1\textsuperscript{st} Muhammad Umar}
\IEEEauthorblockA{\textit{Software Engineering Dept.} \\
\textit{LUT University}\\
Lappeenranta, Finland \\
Muhammad.Umar@lut.fi}
\and

\IEEEauthorblockN{2\textsuperscript{nd} Nasren Azad}
\IEEEauthorblockA{\textit{Software Engineering Dept.} \\
\textit{LUT University}\\
Lappeenranta, Finland \\
Nasren.Azad@lut.fi}
\and
\IEEEauthorblockN{3\textsuperscript{rd} Azeem Akbar}
\IEEEauthorblockA{\textit{Software Engineering Dept.} \\
\textit{LUT University}\\
Lappeenranta, Finland \\
Azeem.Akbar@lut.fi}
\and
\IEEEauthorblockN{4\textsuperscript{rd} Arif Ali Khan}
\IEEEauthorblockA{\textit{M3S Research Group, SEIS Unit} \\
\textit{University of Oulu}\\
Oulu, Finland \\
arif.khan@oulu.fi}
}

\maketitle

\begin{abstract}
In classical physics and engineering, structural dynamics in particular, nonlinear differential equations tend to govern a wide range of problems that typically require high-performance state of the art computing platforms. With the classical computing infrastructure approaching the atomic scale, technological development towards increased computing power has slowed considerably over the past decade. This transition potentially demonstrates an end to Moore's law, with quantum computing emerging as a candidate paradigm for accelerating nonlinear engineering simulations. In this research work, we examine the applicability of quantum algorithms in tandem with current challenges to the governing nonlinear differential equations in structural dynamics. We present an overview of recent progress in quantum algorithms for nonlinear systems solving as well as advancements in quantum hardware technologies. Furthermore, we identify potential pairings between algorithmic approaches and hardware platforms that may enhance computational performance. These developments offer new prospects for the simulation of complex nonlinear structural dynamics.
\end{abstract}


\section{Introduction}

A broad class of problems in classical physics and engineering is governed by nonlinear differential equations, and structural dynamics is no exception \cite{jordan2007nonlinear}. Nonlinear phenomena such as bifurcations, sub-harmonic and super-harmonic resonances, and chaotic response regimes arise routinely in mechanical systems subjected to time-varying loads, and rotor-bearing systems are a particularly demanding example: oil-film instabilities, bearing clearance nonlinearities, and rub-impact interactions all introduce strongly nonlinear restoring and damping forces that are difficult to capture analytically. Resolving these behaviors with sufficient fidelity typically requires dense parametric sweeps and fine time stepping, placing heavy demands on high-performance computing resources, in much the same way that direct numerical simulation of turbulent flows does in nonlinear fluid dynamics \cite{moin1998direct}.

For decades, the steady growth of classical computing power predicted by Moore's law has underpinned progress in simulating such systems. This growth, however, has slowed considerably as the miniaturization of transistors approaches fundamental physical limits \cite{irds2023}. Beyond the practical limits of fabrication, there exist deeper physical bounds on computation itself: the entropy-to-energy ratio of any bounded system is bounded from above \cite{bekenstein1981universal}, and any logically irreversible computation is accompanied by an unavoidable minimum heat dissipation \cite{landauer1961irreversibility}. Together, results of this kind imply an ultimate physical limit on how much computation can be performed per unit of energy and time \cite{lloyd2000ultimate}. These converging constraints motivate the search for a new computing paradigm capable of sustaining performance growth beyond the classical era.

Quantum computing has emerged as a leading candidate for this role. The idea that quantum systems could be simulated more naturally, and potentially more efficiently, by other quantum systems dates back to Feynman \cite{feynman1982simulating}, and has since matured into a broader field encompassing introduction of quantum algorithms in areas constituting machine learning and optimization, and linearized system simulations \cite{nielsen2010quantum, biamonte2017quantum}. A potential result in this area is the quantum algorithm for solving linear systems of equations, which offers an exponential speed-up over classical methods under certain conditions on the system's sparsity and condition number \cite{harrow2009quantum}. Subsequent efforts have had potential results towards improved precision dependent algorithms \cite{childs2017quantum} and extension of relevant techniques towards solution of linear differential equations.

Since most physically relevant systems, including nonlinear structural dynamics, are governed by nonlinear rather than linear differential equations, considerable recent effort has focused on extending quantum algorithms to the nonlinear setting. One line of work embeds nonlinear dynamics into a higher-dimensional linear representation, for instance via Carleman linearization, enabling ordinary nonlinear differential equations to be approximately solved using quantum linear systems techniques \cite{lloyd2020quantum}. This approach has since been extended to dissipative nonlinear systems with provable efficiency guarantees under certain conditions \cite{liu2021efficient}. A complementary line of research uses variational quantum algorithms, which are better suited to near-term noisy intermediate-scale quantum (NISQ) hardware, to solve nonlinear differential equations directly by optimizing parameterized quantum circuits against a cost function encoding the governing equations \cite{lubasch2020variational, kyriienko2021solving}.

Progress in quantum algorithms must be matched by progress in the underlying hardware. Several physical platforms are being pursued in parallel, including superconducting qubits \cite{krantz2019quantum}, which currently underpin some of the largest available quantum processors, and neutral atom arrays, which have recently demonstrated logical qubits realized on reconfigurable atom arrays \cite{bluvstein2024logical}. Each platform offers distinct trade-offs in qubit connectivity, coherence time, and gate fidelity, and industrial road maps published by hardware developers indicate a continued trajectory towards larger qubit counts and improved error correction \cite{irds2023}.

The pairing of quantum nonlinear solvers with hardware platforms was initially proposed by Tennie \emph{et al.} \cite{tennie2025quantum} specifically, in the context of turbulence. Their work followed a review of the existing quantum algorithms and their potential application on the contemporary state of the art quantum hardware platforms. Similarly, in another study, Tennie \emph{et al.}  \cite{tennie2024fokker} presented a systematic framework to solve the nonlinear differential equations utilizing the Fokker--Planck approach. Our work, therefore, tends to follow the framework provided in \cite{tennie2025quantum, tennie2024fokker} and examines whether it can carry over to nonlinear rotor-bearing systems, strictly from a structural dynamics perspective, which lie outside its scope. Our contribution is specific to rotating machinery: the convergence of Carleman linearization is related to the onset of oil whirl, the non-smooth rub-impact force is identified as the main obstacle to mean-field solvers, and harmonic balance with arc-length continuation is outlined with a quantum corrector step. We examine the potential application of quantum algorithms to a proposed nonlinear rotor-bearing system constituting nonlinear differential equations, review the current state of relevant quantum hardware platforms, and identify pairings between algorithmic approaches and hardware architectures that may offer a realistic path towards quantum-accelerated simulation of these systems.

\section{Preliminary discussion}

Quantum computers are fundamentally linear machines. Their evolution is governed by the unitary, linear Schr\"odinger equation. Their ability to manipulate state vectors in exponentially large Hilbert spaces makes them well suited to accelerate linear sub-tasks within dynamical systems simulations, such as the linear stability analysis of a rotor supported on hydrodynamic bearings. However, applying this to nonlinear dynamics of rotor-bearing systems may raise four distinct challenges.

First, the initial state of the rotor, typically the shaft's displacement and velocity vector $\mathbf{u}_{\text{ini}} = (u_1, u_2, \dots, u_d)$ at each degree of freedom together with initial unbalance and misalignment conditions, must be encoded into a quantum state before simulation can begin. As with any quantum simulation, this can be done via amplitude encoding,
\begin{equation}
|\psi_{\text{ini}}\rangle \propto \sum_i u_i |i\rangle,
\end{equation}
which exploits the exponential size of the Hilbert space ($N = \lceil \log_2 d \rceil$ qubits) but may incur significant circuit overhead provided data structure \cite{gonzalez2024efficient}, or via angle encoding, which is circuit-efficient but requires $N = d$ qubits, scaling unfavorably with the number of degrees of freedom in a multi-mass, multi-bearing rotor model.

Second, the classical parameters that define the system, namely bearing stiffness and damping coefficients, oil-film properties, clearance values, and unbalance magnitudes, must be loaded onto the quantum device during computation. This generally requires a quantum random access memory (QRAM), and it has recently been argued that scalable, low-overhead QRAM is unlikely achieved \cite{jaques2023qram}. As with initial-state encoding, this is a challenge common to quantum computing broadly rather than one specific to nonlinear rotor dynamics, and we do not consider it further here.

Third, and central to the present perspective, rotor-bearing systems are governed by strongly nonlinear restoring and damping forces, arising from finite bearing clearances, oil-film cavitation, and rub-impact events, that must be evolved on hardware whose native dynamics are linear and unitary. Because physically meaningful dynamical states are generally not normalized in the $L^2$ sense required of quantum states, realizing this nonlinear evolution demands non-unitary operations, achieved through mechanisms such as projective measurement or embedding the system in an open quantum system. This is the aspect of quantum simulation that is genuinely specific to nonlinear structural dynamics, and it is the focus of the remainder of this paper.

Fourth, extracting the simulation output, whether orbit trajectories, whirl amplitudes, or stability margins of the rotor, from the final quantum state is itself nontrivial. A full readout of all quantum amplitudes carries an exponential cost that would negate any quantum advantage. Efficient extraction therefore requires targeting macroscopic quantities of engineering interest, such as vibration amplitudes or bifurcation indicators, rather than the full state. The classical framework offers a promising route to this kind of efficient partial readout \cite{huang2020predicting}.

\begin{figure}[t]
\centering
\resizebox{\columnwidth}{!}{%
\begin{tikzpicture}[
  font=\scriptsize,
  >={Stealth[length=1.6mm]},
  term/.style={draw, thick, rounded corners=3mm, fill=yellow!35, align=center, minimum height=5mm, inner xsep=4mm},
  cbox/.style={draw, thick, fill=blue!12, align=center, text width=42mm, minimum height=4.5mm, inner ysep=1mm},
  qbox/.style={draw, thick, fill=violet!20, align=center, text width=42mm, minimum height=4.5mm, inner ysep=1mm},
  dec/.style={draw, thick, diamond, aspect=2.4, fill=blue!12, align=center, inner sep=0.5mm},
  sbox/.style={draw, thick, fill=blue!12, align=center, text width=19mm, minimum height=6mm},
  a/.style={->, thick},
  node distance=1.5mm,
]
\node[term] (init) {\textbf{Initialize}};
\node[cbox, below=of init] (asm) {Assemble $\mathbf{M},\mathbf{G},\mathbf{K},\mathbf{F}_u$;\\ set $\mathbf{Q}_{\mathrm{init}},\, ds,\, \mathrm{dir}$};
\node[cbox, below=of asm] (pred) {Predictor (classical continuation)\\ $\mathbf{Q}_1=\mathbf{Q}_0+\mathrm{dir}\cdot ds\cdot z$};
\node[qbox, below=2.5mm of pred] (q1) {Prepare $|R\rangle$; block-encode\\ $\mathbf{J}=\mathbf{Z}(\tilde\Omega)+\partial\hat{\mathbf{F}}_{\!nl}/\partial\mathbf{Q}$};
\node[qbox, below=of q1] (q2) {Block-encoded AFT nonlinearity\\ $\mathrm{QFT}\!\to\!\mathbf{f}_{nl}(\mathbf{q})\!\to\!\mathrm{QFT}^{-1}$};
\node[qbox, below=of q2] (q3) {QLSA solve\\ $|\Delta\mathbf{Q}\rangle\propto \mathbf{J}^{-1}|R\rangle$};
\node[qbox, below=of q3] (q4) {In-register update $\mathbf{Q}\!\leftarrow\!\mathbf{Q}+\Delta\mathbf{Q}$;\\ estimate $\|R\|$};
\node[dec, below=2.5mm of q4] (conv) {Converged?\\[-1pt] {\footnotesize $\|R\|$ small}};
\node[sbox, left=9mm of conv] (adapt) {Adapt $ds$;\\ retry};
\node[qbox, below=2.5mm of conv] (read) {Estimate FRF observable\\ ampl.\ est.\ / classical shadows};
\node[cbox, below=of read] (store) {Store $\mathbf{X}(:,n)=\mathbf{Q}_2$;\ $\mathbf{Q}_0\!\leftarrow\!\mathbf{Q}_2$};
\node[sbox, right=9mm of store] (post) {Post-process:\\ plot FRF};
\node[dec, below=4mm of store] (sweep) {$\tilde\Omega>\tilde\Omega_e$?};
\node[term, below=2.5mm of sweep] (term) {\textbf{Terminate}};
\begin{scope}[on background layer]
  \node[draw, dashed, thick, rounded corners=2mm, fill=violet!7,
        fit=(q1)(q4), inner sep=2.2mm,
        label={[font=\scriptsize\itshape, yshift=1pt]above:Quantum corrector (replaces \texttt{fsolve})}] (qreg) {};
\end{scope}
\draw[a] (init) -- (asm);
\draw[a] (asm) -- (pred);
\draw[a] (pred) -- (q1);
\draw[a] (q1) -- (q2);
\draw[a] (q2) -- (q3);
\draw[a] (q3) -- (q4);
\draw[a] (q4) -- (conv);
\draw[a] (conv) -- node[above, font=\scriptsize]{No} (adapt);
\draw[a] (adapt.north) |- (q1.west);
\draw[a] (conv) -- node[right, font=\scriptsize, pos=0.35]{Yes} (read);
\draw[a] (read) -- (store);
\draw[a] (store) -- (post);
\draw[a] (store) -- (sweep);
\draw[a] (sweep) -- node[right, font=\scriptsize]{Yes} (term);
\draw[a] (sweep.west) -- ++(-30mm,0) node[above right, font=\scriptsize, pos=0.0]{No} |- (pred.west);
\node[draw, fill=blue!12, minimum width=3mm, minimum height=3mm, right=16mm of q1.north east, anchor=west] (lc) {};
\node[right=1mm of lc, font=\scriptsize] {Classical};
\node[draw, fill=violet!20, minimum width=3mm, minimum height=3mm, below=2mm of lc.west, anchor=west] (lq) {};
\node[right=1mm of lq, font=\scriptsize] {Quantum};
\end{tikzpicture}%
}
\caption{Algorithm for frequency-response analysis of a nonlinear rotor by harmonic balance with arc-length continuation in tandem with quantum computation}
\label{Figure_1}
\end{figure}
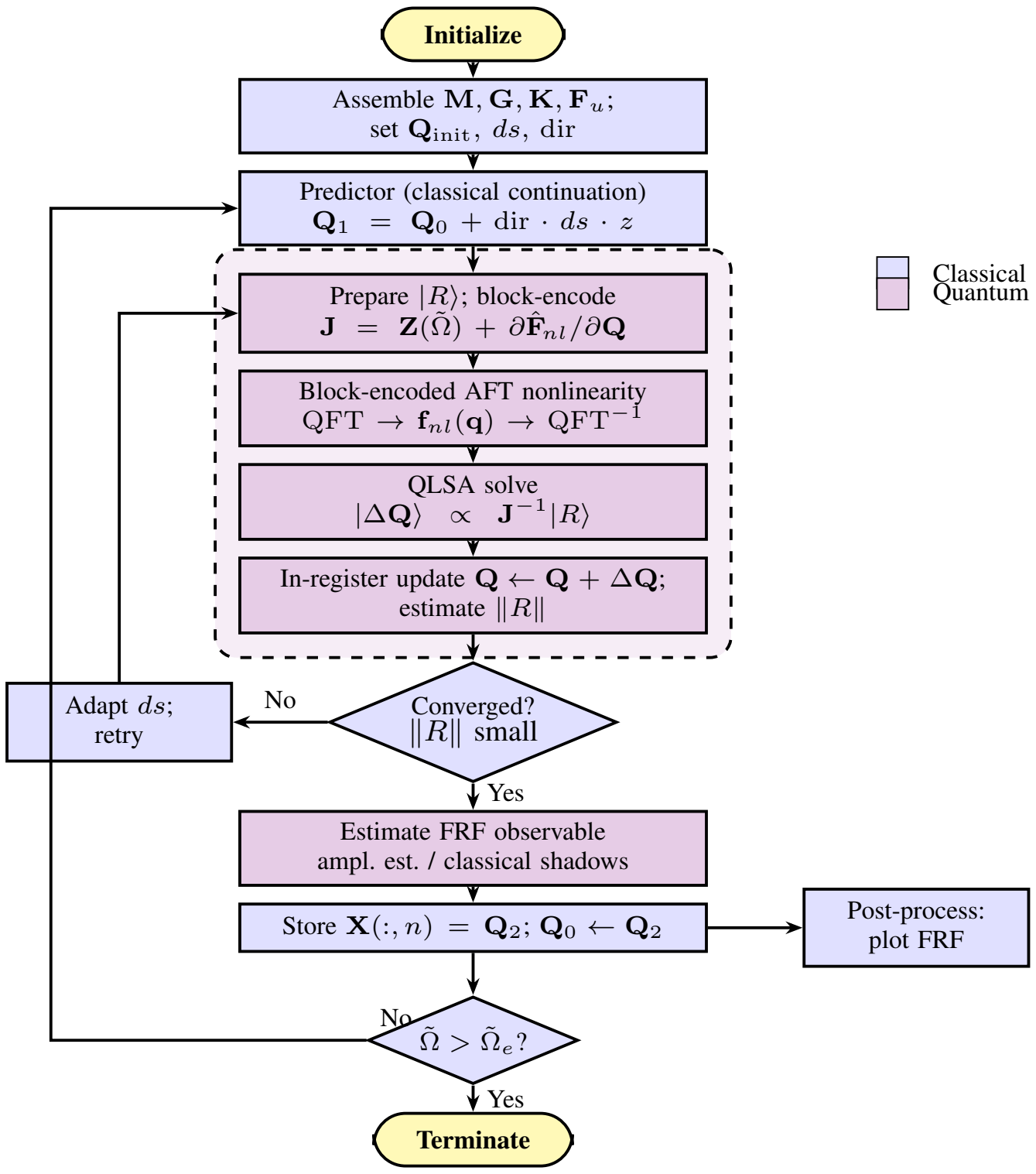

In summary, challenges one, two, and four are shared by any quantum simulation task and are not unique to rotor-bearing dynamics. Challenge three, realizing nonlinear evolution on inherently linear hardware, is however the defining obstacle for this application, and it is this challenge that motivates our review of quantum nonlinear solver algorithms. An overall algorithm for the problem can be viewed in Figure~\ref{Figure_1}. 

\section{Quantum algorithms for nonlinear structural dynamics}

The available algorithms fall into three families: hybrid classical-quantum algorithms, mean-field quantum solvers, and linearization schemes. They differ significantly in their data encoding strategies, hardware requirements, and computational scaling. Characteristics that, with anticipated advances in hardware, tend to shape the role of quantum computing in nonlinear structural dynamics.

\begin{figure}[!t]
\centering
\includegraphics[width=\linewidth]{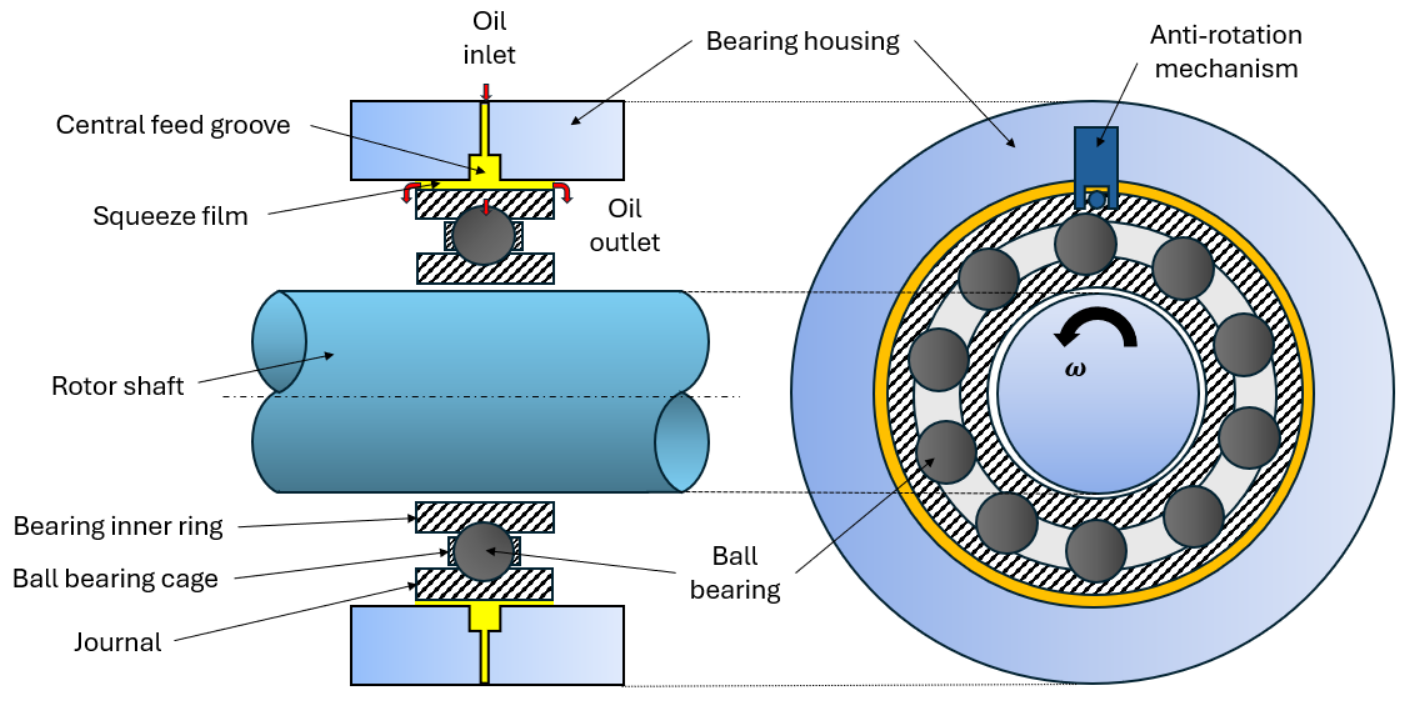}
\caption{Rotor-Bearing configuration for the proposed system \cite{umar2026continuation}}
\label{Figure_2}
\end{figure}

Throughout, we adopt as a model problem the semi-discretized equations of motion of a flexible rotor in Figure~\ref{Figure_2} carried on hydrodynamic bearings,

\begin{equation}
\mathbf{M}\ddot{\mathbf{u}}+\left(\mathbf{C}+\Omega\,\mathbf{G}\right)\dot{\mathbf{u}}+\mathbf{K}\mathbf{u}
=\mathbf{F}_{\mathrm{u}}(\Omega,t)+\mathbf{F}_{\mathrm{nl}}(\mathbf{u},\dot{\mathbf{u}}),
\label{eq:eom}
\end{equation}
in which $\mathbf{M}$, $\mathbf{C}$ and $\mathbf{K}$ are the mass, damping and stiffness matrices of a finite-element shaft model with $d$ degrees of freedom, $\Omega\mathbf{G}$ is the skew-symmetric gyroscopic contribution at spin speed $\Omega$, and $\mathbf{F}_{\mathrm{u}}\propto m\varepsilon\Omega^{2}$ is the residual-unbalance excitation. The term $\mathbf{F}_{\mathrm{nl}}$ collects the genuinely nonlinear forces: the oil-film reactions of the journal bearings, which grow without bound as the journal approaches the clearance circle \cite{adiletta1996chaotic}; the destabilizing tangential component responsible for oil whirl and whip \cite{muszynska1986whirl}; and the non-smooth contact forces of rub-impact events \cite{chu1998bifurcation}. Writing \eqref{eq:eom} in first-order form,
\begin{equation}
\dot{\mathbf{x}}=\mathbf{f}(\mathbf{x},t),\qquad
\mathbf{x}=\begin{bmatrix}\mathbf{u}\\ \dot{\mathbf{u}}\end{bmatrix}\in\mathbb{R}^{2d},
\label{eq:state}
\end{equation}
identifies the object that must be embedded in a quantum computation. The three families differ principally in \emph{how} that embedding is performed: by optimizing a parameterized ansatz against the residual of \eqref{eq:state}, by generating an effective nonlinearity through symmetric coupling of many copies of a register, or by trading nonlinearity for dimension and handing a linear surrogate of \eqref{eq:state} to a quantum linear solver.

\subsection{Hybrid classical-quantum algorithms}

The absence of large-scale, error-corrected processors has motivated a family of algorithms designed to extract useful work from NISQ devices. Every member shares one structural feature: the differential equation is not integrated directly but recast as a minimization problem whose optimum coincides with the approximate solution. A trial trajectory $\mathbf{x}_{\boldsymbol{\theta}}(t)$ is represented by a parameterized circuit $U(\boldsymbol{\theta})$; the processor evaluates a loss functional penalizing violation of the governing equation,
\begin{equation}
\mathcal{L}(\boldsymbol{\theta})=\sum_{k}\left\|\dot{\mathbf{x}}_{\boldsymbol{\theta}}(t_{k})-\mathbf{f}\!\left(\mathbf{x}_{\boldsymbol{\theta}}(t_{k}),t_{k}\right)\right\|^{2}
+\lambda\left\|\mathbf{x}_{\boldsymbol{\theta}}(0)-\mathbf{x}_{\mathrm{ini}}\right\|^{2},
\label{eq:loss}
\end{equation}
while a classical optimizer updates $\boldsymbol{\theta}$. Nonlinearity is never enacted by the hardware; it is confined to the classical evaluation of $\mathbf{f}$. This is what makes the approach implementable today, and equally what limits the guarantees attachable to it.

\emph{Tensor-network variational solvers.} In the scheme of Lubasch \emph{et al.} \cite{lubasch2020variational}, the trial solution is amplitude-encoded and $\mathcal{L}$ is assembled from tensor-network contractions over several copies of the state that interact non-locally with an ancilla. Amplitude encoding is the decisive advantage: a shaft discretized into $2d$ state variables occupies only $\lceil\log_{2}(2d)\rceil$ qubits, so meshes far finer than those affordable classically become representable. The costs are the high connectivity the non-local operations demand, and the absence of any convergence bound for the variational stage.

\emph{Differentiable quantum circuits.} Kyriienko \emph{et al.} \cite{kyriienko2021solving} instead encode the independent variable through a feature map that writes data into rotation angles, and expand the solution in Chebyshev polynomials. Derivatives are obtained analytically via parameter-shift rules, so the residual in \eqref{eq:loss} is evaluated on a collocation grid without finite differences, and the circuit avoids expensive many-qubit gates, suiting hardware of limited connectivity; the price is the $N=2d$ qubit cost of angle encoding. Two features suit rotordynamics: the solution is a differentiable function of time, so the velocity-dependent oil-film forces are available analytically; and the feature map admits the spin speed $\Omega$ as a second input, so one trained circuit can represent the unbalance response surface $\mathbf{u}(t;\Omega)$ of an entire run-up.

\emph{Quantum reservoir computing.} The third ansatz descends from data-driven reservoir computing. It exploits the exponential dimension of Hilbert space to form a high-dimensional reservoir state, trained on time series and read out by a classical linear layer \cite{pfeffer2022hybrid}. It is heuristic, with no convergence theory, but reproduces low-dimensional chaos of the Lorenz-63 type using only a few strongly entangled qubits \cite{pfeffer2022hybrid}. Rub-impact and oil-whirl rotors, reduced to their dominant modes, generate attractors of the same class, so a reservoir trained on proximity-probe orbit data is a plausible near-term surrogate for vibration forecasting and condition monitoring. It is, however, an emulator, not a first-principles solver of \eqref{eq:eom}, and cannot explore regimes absent from its training set.

A fourth possibility, specific to structural dynamics, is to accelerate harmonic balance: each Newton step on the algebraic residual in the Fourier coefficients \cite{cameron1989alternating} is a sparse linear solve, hence a candidate for the quantum linear systems algorithm \cite{harrow2009quantum, childs2017quantum}, viable only if the nonlinear force evaluation is block-encoded, so the iteration never leaves the register.

Hybrid algorithms are the only family executable on existing hardware, and are therefore the natural vehicle for proof-of-principle demonstrations on rotor systems. Two caveats temper this. The residual loss \eqref{eq:loss} is a \emph{global} cost over the full $2d$-dimensional state, and global costs on deep hardware-efficient ansatz, in which gradients vanish exponentially with qubit number \cite{mcclean2018barren}. Reformulating \eqref{eq:loss} as a sum of local terms and building ansatz from the rotor's linear modal basis appears necessary rather than optional. Set against this, evidence that variational minima are robust to moderate gate infidelity \cite{gentini2020noise} supports the conjecture that hybrid solvers will tolerate NISQ imperfections.

\subsection{Mean-field nonlinear solvers}

The mean-field solver of Lloyd \emph{et al.} \cite{lloyd2020quantum} manufactures nonlinearity on the device rather than delegating it to a classical co-processor. If $n\gg1$ identical copies of a state $|\psi\rangle=\sum_{i}x_{i}|i\rangle$ are coupled through a permutation-symmetric interaction, the reduced dynamics of any single copy is governed, to leading order in $1/n$, by a mean field generated by the remaining copies. That field depends on the amplitudes $x_{i}$ themselves, so the evolution of an individual copy is nonlinear even though the ensemble evolves unitarily. Encoding the variables of \eqref{eq:state} in $x_{i}(t)$, an approximate nonlinear integration is recovered by measuring one copy. Forward-Euler steps are applied either by matrix inversion with a quantum linear system algorithm (QLSA) such as Harrow--Hassidim--Lloyd \cite{harrow2009quantum}, or, more cheaply, as a matrix multiplication $|\Psi_{t_{k+1}}\rangle=(\mathbf{I}+\Delta t\,\mathbf{A})|\Psi_{t_{k}}\rangle$ followed by measurement-and-postselection; the non-unitary propagator is dilated by block encoding or by linear addition of unitaries \cite{tennie2024fokker}. For arbitrary nonlinear systems the required interaction is a permutation-symmetric Hamiltonian.

\begin{equation}
\mathcal{H}=\sum_{\varsigma\in S_{n}}H_{\varsigma(1),\dots,\varsigma(m)},
\label{eq:symH}
\end{equation}

where $S_{n}$ is the symmetric group and $m$ is the leading degree of the polynomial vector field. Every copy must be able to interact with every other, so anywhere-to-anywhere connectivity is strongly preferred; on a planar, nearest-neighbour architecture the swap overhead grows quadratically in $n$.

The number of copies $n$ grows linearly with integration time, while amplitude encoding stores the $2d$ variables in $\lceil\log_{2}(2d)\rceil$ qubits, so the register holds about $n\lceil\log_{2}(2d)\rceil$ qubits. A rotor reduced to $d=500$ degrees of freedom occupies $10$ qubits per copy; integrating over $100$ steps needs $n\approx100$ copies, hence roughly $1000$ qubits, within trapped-ion and neutral-atom roadmaps for the late 2020s, yet orders of magnitude short of the $10^{4}$--$10^{6}$ steps needed for a full run-up or a chaotic rub-impact attractor. It is realistic, then, for short transients or one branch of a bifurcation diagram, but not long-time integration.

Equation \eqref{eq:symH} presupposes a polynomial vector field, and its degree $m$ sets the arity of the interaction. This interacts with rotordynamic modelling in three ways. A Jeffcott rotor with cubic support stiffness yields a Duffing field of degree $m=3$, accommodated naturally: odd terms arise directly from the symmetric coupling, even terms via dummy variables held at unity, and the harmonic unbalance force is absorbed by appending two states that enter linearly. The short-bearing oil film, by contrast, is a rational function of eccentricity, singular as the journal approaches the clearance circle \cite{adiletta1996chaotic}; a polynomial surrogate can be fitted over a bounded envelope, but its error grows precisely in the large-amplitude whirl regime that motivates the simulation. Most seriously, rub-impact is non-smooth: the contact force is switched by a Heaviside function of the radial clearance and is at best piecewise linear \cite{chu1998bifurcation}, so a faithful polynomial regularization demands high degree $m$, and $m$ enters \eqref{eq:symH} as the interaction arity. In our assessment this, rather than qubit count, is the dominant obstacle to mean-field solvers for rotor-bearing systems, and it has no analogue in the fluid-dynamical setting for which the algorithm was conceived. The gyroscopic term is linear and poses no difficulty, though it renders the linear part non-normal, with consequences discussed in the following section.

\subsection{Linearization-based schemes}
\label{sec:lin}

Since quantum computers are effectively linear machines, it is natural to seek a near linear representation of a nonlinear system as a precursor to integration. The trade is nonlinearity for dimension, favorable on quantum hardware, because amplitude encoding renders the dimensional penalty logarithmic, whereas classically it is prohibitive.

\emph{Carleman linearization} applies to quadratic vector fields,

\begin{equation}
\dot{\mathbf{x}}=\mathbf{F}_{1}\mathbf{x}+\mathbf{F}_{2}\left(\mathbf{x}\otimes\mathbf{x}\right)+\mathbf{F}_{0}(t),
\label{eq:quad}
\end{equation}

which is less restrictive than it appears: any polynomial system reduces to \eqref{eq:quad} by quadratization, e.g. a Duffing rotor via $w=q^{2}$, so that the cubic term $q^{3}$ becomes the quadratic product $wq$. Defining tensor powers $\mathbf{y}_{j}=\mathbf{x}^{\otimes j}$ generates a block-tridiagonal hierarchy that is truncated at order $N$, time-discretized, and solved with a QLSA \cite{liu2021efficient}; the query complexity scales as $\tilde{\mathcal{O}}(qT^{2}/\epsilon)$ and only polylogarithmically in the state dimension, the source of the claimed exponential advantage. Higher-order integrators and rescaling improve the time and precision dependence \cite{krovi2023improved}. The guarantee is conditional: convergence is proved only when dissipation dominates the combined strength of nonlinearity and inhomogeneity,
\begin{equation}
R=\frac{\|\mathbf{x}(0)\|\,\|\mathbf{F}_{2}\|}{\left|\mathrm{Re}\,\lambda_{1}(\mathbf{F}_{1})\right|}<1,
\label{eq:R}
\end{equation}
where $\lambda_{1}$ is the least-damped eigenvalue of the linear part; a lower bound establishes intractability for $R\geq2$ \cite{liu2021efficient}. Later work relaxes diagonalizability to a negative log-norm condition \cite{krovi2023improved} and obtains grid-independent criteria for related systems.

For rotor-bearing dynamics, condition \eqref{eq:R} is the crux, and to our knowledge this connection has not been drawn in the rotordynamic context. The denominator $\mathrm{Re}\,\lambda_{1}(\mathbf{F}_{1})$ is the least-damped eigenvalue of the linearized system, whose sign change at the instability threshold speed $\Omega_{\mathrm{th}}$ \emph{defines} the onset of oil whirl \cite{muszynska1986whirl}; hence $R\rightarrow\infty$ as $\Omega\rightarrow\Omega_{\mathrm{th}}^{-}$. The provably efficient regime is exactly the sub-threshold one (steady unbalance response, passage through critical speeds, decay of transients), whereas the questions of greatest engineering value (the limit-cycle amplitude born at the Hopf bifurcation, the onset of whip, rub-impact chaos) lie outside it. Two conclusions follow. First, $R$ is computable cheaply from the linearized model and furnishes an \emph{a priori} certificate delimiting where a quantum Carleman solver may be trusted; its divergence is itself a bifurcation indicator. Second, the design measures that reduce $R$ (squeeze-film dampers, added external damping, tilting-pad bearings) identify the rotors that are the natural first targets. We note also that \eqref{eq:quad} retains the inhomogeneity $\mathbf{F}_{0}(t)$, so the unbalance may be kept as a forcing term; autonomizing it, as the mean-field solver requires, would append undamped harmonic states and destroy the dissipativity on which \eqref{eq:R} rests. Carleman linearization is the polynomial-observable case of the Koopman operator, whose Koopman--von Neumann form recasts the Liouville equation as a Schr\"odinger equation directly implementable by Hamiltonian simulation \cite{joseph2020koopman}; a rotor-specific dictionary of observables is an obvious and unexplored route to a physically informed embedding.

\emph{The Fokker--Planck approach} abandons the trajectory and evolves the probability density $\rho(\mathbf{x},t)$ \cite{tennie2024fokker}. Under drift $\mathbf{f}(\mathbf{x})$ and diffusion $D$,
\begin{equation}
\partial_{t}\rho=-\sum_{i}\partial_{x_{i}}\!\left[f_{i}(\mathbf{x})\,\rho\right]+\sum_{i}\partial^{2}_{x_{i}}\!\left[D\rho\right],
\label{eq:fp}
\end{equation}
a \emph{linear} partial differential equation however nonlinear the drift. Semi-discretizing phase space yields a sparse master equation $\dot{\mathbf{p}}=\mathbf{F}\mathbf{p}$; amplitude-encoding $\mathbf{p}$ stores $N$ points per coordinate in $\lceil\log_{2}N\rceil$ qubits, and integration proceeds by repeated Hamiltonian simulation and postselection, with amplitude amplification bounding the repeat-until-success overhead. The output is a distribution rather than a trajectory, arguably the strongest point of contact with rotordynamic practice, since machinery is certified against tolerances on clearance, unbalance and viscosity rather than a single trajectory, and the diffusion term is physically meaningful. The propagated density delivers the exceedance probability $\mathrm{P}(\|\mathbf{u}\|>u_{\mathrm{lim}})$ directly, without the $\mathcal{O}(M^{-1/2})$ error of a Monte Carlo campaign, and exposes coexisting attractors and their basins; classical shadows \cite{huang2020predicting} supply the partial-readout primitive. The cost is dimensional ($N^{2d}$ grid points classically but only $2d\lceil\log_{2}N\rceil$ qubits), so the approach pairs naturally with modal reduction to the few critical modes.

Both schemes terminate in a linear, non-Hermitian system that must be simulated on unitary hardware. The warped phase transformation of Jin, Liu and Yu \cite{jin2023schrodingerisation} maps any such system into a Schr\"odinger equation in one added dimension, applying without modification to the Carleman hierarchy, to the master equation from \eqref{eq:fp}, and to the Liouville representation of \eqref{eq:state}. This carries particular weight for rotating machinery, because the gyroscopic coupling renders $\mathbf{F}_{1}$ non-normal before any nonlinearity is introduced; unlike a symmetric structure, a rotor admits no direct Hamiltonian simulation even of its linear dynamics, so some form of dilation is unavoidable and the choice among block encoding, linear combination of unitaries and Schr\"odingerization is a genuine design decision.

Linearization-based solvers are the only family carrying provable end-to-end complexity bounds. Circuit depths of $10^{3}$--$10^{5}$ layers and hundreds of logical qubits place them beyond the NISQ era \cite{sanavio2023lattice}, and the sparse, tensor-structured but non-local Hamiltonians they generate reward high connectivity and mature error correction. These structural properties (data encoding, connectivity, provability, and the principal rotor-specific obstacle each family faces) determine the algorithm-hardware pairings developed in Section~\ref{sec:pairings}.

\section{Quantum computing hardware}
\label{sec:hardware}

Quantum algorithms require a physical realization of qubits and controlled evolution, in one of two modes: the universal gate model, in which any unitary is approximated from single-qubit rotations and an entangling gate, or direct Hamiltonian simulation of dynamics structurally similar to a device's native Hamiltonian. Of the platforms pursued over the past two decades, three are presently the most promising for the solvers of Section~III: superconducting circuits, trapped ions, and neutral atoms; photonic and semiconductor-spin processors remain at smaller scale or lower fidelity and are not discussed further. The decisive development since these solvers were proposed is that error correction has moved from proposal to demonstration, and, as detailed below, it has done so first on the trapped-ion and neutral-atom platforms. Table~\ref{tab:hw} lists representative parameters.

\subsection{Superconducting circuits}

Superconducting processors use quantum degrees of freedom in nonlinear $LC$ circuits, whose two lowest levels form a qubit. Capacitive and inductive coupling between neighbouring anharmonic oscillators yields an effective Hamiltonian.

\begin{equation}
H=\sum_{i}\Big[\omega_{i}b_{i}^{\dagger}b_{i}(1+\alpha_{i}b_{i}^{\dagger}b_{i})+(\epsilon_{i}b_{i}+\mathrm{h.c.})\Big]+\!\!\sum_{\langle i,j\rangle}\!\!J_{ij}(b_{i}b_{j}^{\dagger}+\mathrm{h.c.}),
\label{eq:sc}
\end{equation}

where $b_i$ are ladder operators, $\epsilon_i$ are tunable microwave drives, and the double sum runs only over neighbouring pairs \cite{krantz2019quantum}. This nearest-neighbour coupling, on a heavy-hex or square lattice, is the defining limitation on connectivity. Gates are fast (tens of nanoseconds), and processors are the largest available: IBM's 156-qubit Heron and 120-qubit Nighthawk, the latter rated for circuits of some $5000$ two-qubit gates \cite{ibm2025roadmap}. Still, two-qubit fidelities near $0.99$ and manufacturing variability between qubits limit circuit depth. Below-threshold error correction has been demonstrated \cite{acharya2024quantum}, and developer roadmaps target fault-tolerant operation towards the end of the decade \cite{ibm2025roadmap}. The combination of scale, speed and gate-based control makes superconducting hardware the natural substrate for NISQ hybrid solvers.

\subsection{Trapped ions}

Trapped-ion processors encode qubits in internal electronic states of ions confined by time-varying fields. A shared vibrational (phonon) mode couples the ions on a star-like graph, whose central node mediates an effective anywhere-to-anywhere connectivity; for $N$ ions the native Hamiltonian is,

\begin{equation}
H=\sum_{i=1}^{N}H_{i}(t)+\lambda_{i}(t)\big(\sigma_{i}^{+}a+\sigma_{i}^{-}a^{\dagger}\big),
\label{eq:ion}
\end{equation}

with $\sigma_i^{\pm}$ raising and lowering the $i$-th qubit and $a,a^{\dagger}$ acting on the phonon mode \cite{bruzewicz2019trapped}. Coherence times reach minutes and gate fidelities are the highest of any platform, with all-pairs two-qubit fidelity of $0.9992$ on Quantinuum's Helios and above $0.9999$ reported by IonQ, at the cost of slow (microsecond) gates. The historical obstacle, that no more than a few dozen ions can share one trap, is being addressed by shuttling ions between zones and by photonic interconnects between modules \cite{ionq2025roadmap}. Crucially for the fault-tolerance-hungry solvers of Section~III, trapped ions now yield the most efficient error correction demonstrated: Helios realizes $48$ logical qubits from $98$ physical, a $2{:}1$ ratio \cite{quantinuum2025helios}.

\subsection{Neutral atoms}

Neutral-atom processors trap atoms in reconfigurable optical-tweezer arrays and entangle them through the Rydberg blockade, in which exciting one atom to a high-lying Rydberg state suppresses excitation of a neighbour. The effective Hamiltonian is,

\begin{equation}
H=\sum_{i}\frac{\Omega_{i}}{2}\sigma_{i}^{x}-\sum_{i}\delta_{i}\,n_{i}+\sum_{i<j}\frac{C_{6}}{r_{ij}^{6}}\,n_{i}n_{j},
\label{eq:ryd}
\end{equation}

where $\Omega_i$ is the Rabi drive, $\delta_i$ the detuning, $n_i$ the Rydberg occupation and $C_6/r_{ij}^{6}$ the van der Waals interaction \cite{henriet2020quantum}. The blockade is strongly non-local, and physically transporting atoms yields an effective anywhere-to-anywhere connectivity limited only by its range. Atoms are identical by physics, eliminating fabrication variability, and processors of $1000$--$1200$ physical qubits are in operation, with nuclear-spin coherence of tens of seconds \cite{bluvstein2024logical}. A drawback is the long initialization time of hundreds of milliseconds. The platform has produced striking error-correction results: $48$ logical qubits demonstrated earlier \cite{bluvstein2024logical} and, more recently, dozens of distance-four logical qubits on a few hundred physical atoms with below-threshold performance. Developer roadmaps target $10^{4}$ physical and of order $100$ logical qubits \cite{quera2025logical, pasqal2025roadmap}. The union of scale, high connectivity and demonstrated fault tolerance makes neutral atoms a prime candidate for the most demanding solvers.

\begin{table}[t]
\caption{Representative performance parameters of current quantum computing hardware (approximate, 2025--2026)}
\label{tab:hw}
\begin{center}
\scriptsize
\begin{tabular}{|p{1.35cm}|p{1.55cm}|p{1.55cm}|p{1.55cm}|}
\hline
& \textbf{Super-conducting} & \textbf{Trapped ion} & \textbf{Neutral atom} \\
\hline
Coherence & ${\sim}100\,\mu$s & minutes & seconds \\
\hline
1Q / 2Q fidelity & $0.9999$ / ${\sim}0.99$ & $>0.99999$ / ${\sim}0.999$ & ${\sim}0.999$ / ${\sim}0.997$ \\
\hline
Gate time & $10$--$100\,$ns & $10$--$100\,\mu$s & ${\sim}1\,\mu$s \\
\hline
Connectivity & nearest-neighbour & all-to-all & high, range-limited \\
\hline
Physical qubits & ${\sim}120$--$160$ & ${\sim}50$--$100$ & ${\sim}1000$--$1200$ \\
\hline
Logical qubits & proof-of-concept & ${\sim}48$ & dozens \\
\hline
\end{tabular}
\end{center}
\end{table}

\begin{table*}[t]
\caption{A representative cross-section of quantum hardware vendors, their present capabilities, and stated development targets relevant to future quantum-algorithm-driven simulation of nonlinear rotor-bearing dynamics \cite{tennie2025quantum}}
\label{tab:hardware}
\centering
\begin{tabular}{|l|l|p{11.5cm}|}
\hline
\textbf{Hardware developer} & \textbf{Technology} & \textbf{Present capability and stated development targets} \\
\hline
IBM & Superconducting circuits &
The 1121-qubit Condor processor and the serially connected 133-qubit Heron devices currently represent IBM's most advanced hardware. Future work targets around 200 error-corrected logical qubits capable of executing on the order of $10^{8}$ gates by 2029, with further scaling to roughly 2000 logical qubits envisaged in the 2030s \cite{ibm2024roadmap}. \\
\hline
Google Quantum AI & Superconducting circuits &
Quantum supremacy was first demonstrated in 2019 on the 54-qubit Sycamore processor \cite{arute2019quantum}. Near-term efforts are directed at a logical qubit capable of executing about $10^{6}$ gates by 2025, with a longer-term goal of roughly $10^{6}$ physical qubits as the basis for a fault-tolerant device within the next decade \cite{googleqai2024}. \\
\hline
Atom Computing & Neutral atoms &
A 1180-qubit processor based on the nuclear spins of optically trapped neutral atoms was reported in 2023 \cite{atomcomputing2023}. \\
\hline
Rigetti & Superconducting circuits &
Current development is focused on improving gate fidelities for an 84-physical-qubit processor, alongside plans for a 336-physical-qubit ``Lyra'' processor \cite{rigetti2023roadmap}. \\
\hline
QuEra & Neutral atoms &
A programmable processor encoding 48 error-corrected logical qubits across up to 280 physical qubits in reconfigurable neutral-atom arrays was demonstrated in 2023 \cite{bluvstein2024logical}. Future plans target more than $10^{4}$ physical qubits and over 100 encoded logical qubits \cite{quera2023roadmap}. \\
\hline
Quantinuum & Trapped ions &
The current H2 processor offers 32 fully connected qubits. The roadmap targets 10 error-corrected logical qubits by 2025, with a longer-term goal of 1000 logical qubits \cite{quantinuum2024breakthrough}. \\
\hline
Pasqal & Neutral atoms &
Processors with approximately 100 qubits were fielded in 2024, with a roadmap targeting a 10,000 physical-qubit device and a scalable logical-qubit architecture by 2026 \cite{pasqal2024roadmap}. \\
\hline
IonQ & Trapped ions &
Performance is benchmarked using Algorithmic Qubits (AQ), a use-case-based metric covering optimization, quantum simulation, and quantum machine learning tasks. The current value of AQ~35 is targeted to increase to AQ~1024 by 2028 \cite{ionq2024aq35}. \\
\hline
\end{tabular}
\end{table*}

\section{Pairing algorithms and hardware}
\label{sec:pairings}

Although each platform of Section~\ref{sec:hardware} implements a universal model in principle, limited circuit depth means that in practice a task-optimised pairing of algorithm and hardware is required. Comparing the structural demands of the three solver families with the parameters of Table~\ref{tab:hw}, we argue for three pairings, arguments rather than strict rules, each resting on a structural property of the algorithm rather than on any single hardware metric.

\subsection{Hybrid solvers and superconducting circuits}

Hybrid solvers evaluate a loss function encoded in a parameterized circuit and were, in several cases, designed for noisy gate-based superconducting processors of limited connectivity. Their tolerance of moderate gate infidelity \cite{gentini2020noise} and the scale of superconducting devices make these the natural platform for a proof-by-demonstration route to upscaling; the low native connectivity of \eqref{eq:sc} is least damaging here, since the differentiable-circuit ansatz avoids many-qubit gates. For rotordynamics this is the only pairing realizable today: a two-degree-of-freedom Jeffcott rotor with cubic support stiffness is small enough to run on existing hardware while still exhibiting the nonlinearity of interest. 

\subsection{Mean-field solvers and trapped ions}

The mean-field solver rests on the permutation-symmetric interaction \eqref{eq:symH}, which demands that every copy of the state reach every other. This is met natively by the star-graph connectivity \eqref{eq:ion} of trapped ions, whose phonon bus mediates an effective all-to-all coupling, and whose high two-qubit fidelities suit the many symmetric operations the solver requires. The resource estimate of Section~III (about $1000$ qubits for a $1000$-variable rotor integrated over $100$ steps) is consistent with trapped-ion roadmaps for the late 2020s, now given credibility by the logical-qubit demonstrations on Helios \cite{quantinuum2025helios, ionq2025roadmap}. The rotor-specific caveats are those already identified: the interaction arity grows with the polynomial degree needed to capture rub-impact, and the unbalance force must be handled without autonomizing the system.

\subsection{Linearization-based solvers and neutral atoms}

Linearization-based solvers rely on efficient Hamiltonian simulation of sparse but non-local operators, and their circuit depths of $10^{3}$--$10^{5}$ layers place them firmly in the fault-tolerant regime. Neutral-atom processors combine the high, reconfigurable connectivity suited to non-local Hamiltonians with the most advanced demonstrated error correction outside the trapped-ion platform \cite{quera2025logical}, making them the likeliest first host at engineering-relevant sizes. Notably, error correction has matured fastest on precisely the two platforms paired here with the fault-tolerance-hungry solver families, so trapped ions are now also credible here, while superconducting circuits retain their advantage for NISQ hybrid work. For rotordynamics, $R<1$ confines the provably efficient Carleman regime to sub-threshold operation; the Fokker--Planck variant sidesteps this by returning a certified probability density that matches how rotating machinery is actually certified.

\section{Summary and conclusion}

This conference paper focused principally on whether quantum computing can potentially speed up the engineering simulations of rotor-bearing systems within the framework of nonlinear structural dynamics. For the proposed rotor-bearing system, the parameters concerned in tandem with the evolution of nonlinear restoring forces were assessed accordingly from the perspective of quantum algorithms combined with the system's governing equations of motion. The proposed pairings between potential quantum algorithms and hardware involved combining hybrid solvers with superconducting circuits, mean-field solvers with trapped ions, and linearization-based solvers with neutral atoms. Four findings proved specific to rotating machinery. The Carleman dissipativity ratio acquired a direct rotordynamic meaning, doubling as a validity certificate and an oil-whirl instability indicator; rub-impact non-smoothness, rather than qubit count, binds the mean-field approach; gyroscopic coupling renders the linearized operator non-normal, making unitary dilation unavoidable even for the linear dynamics; and the Fokker-Planck formulation returns a probability density that aligns naturally with the tolerance-based way rotating machinery is certified. Resource estimates, of order a thousand qubits for a reduced rotor yet orders of magnitude short of the time steps a full run-up or chaotic attractor demands, preclude any near-term claim of quantum advantage. The contribution is instead more foundational: the obstacles are now identifiable, structural rather than incidental, and distinct in kind from those met in fluid dynamics. Potential next steps follow, benchmarking a variational solver on a two-degree-of-freedom Jeffcott rotor, constructing block-encodable oil-film surrogates, extending Carleman convergence theory to weakly unstable systems, and quantifying classical-shadow readout costs, so that proof-of-principle demonstrations on reduced rotor models appear feasible within the NISQ era, whereas a provably advantageous simulation of a complete rotor-bearing system remains a fault-tolerant prospect for the coming decade.

\section*{Acknowledgment}

The authors thank the members of their respective institutions for helpful discussions.

\end{document}